\documentclass[11pt,a4paper]{article}
\usepackage[margin=25mm,top=23mm,bottom=24mm,footskip=12mm]{geometry}
\usepackage{amsmath,amssymb,booktabs,graphicx,microtype}
\usepackage{tikz}
\usepackage[font=small,labelfont=bf]{caption}
\usepackage{placeins,url,hyperref}
\definecolor{navy}{HTML}{173652}
\definecolor{teal}{HTML}{006C70}
\definecolor{rust}{HTML}{A3422C}
\definecolor{ink}{HTML}{16293D}
\definecolor{axisink}{HTML}{58697A}
\definecolor{gridcolor}{HTML}{CED8DE}
\definecolor{fcurve}{HTML}{006D68}
\definecolor{gcurve}{HTML}{55359A}
\definecolor{limitink}{HTML}{B13914}
\hypersetup{colorlinks=true,linkcolor=navy,citecolor=teal,urlcolor=teal,
 pdfauthor={Aviv Orly},pdftitle={Comment on "Analytical fits to the synchrotron functions"}}
\newcommand{\Affiliation}{School of Physics and Astronomy, Tel-Aviv University, Tel-Aviv 69978, Israel}
\newcommand{\Correspondence}{E-mail: \nolinkurl{avivbinyaminorly@gmail.com}}
\newcommand{\FO}{\mathrm{FO}}
\newcommand{\er}{\varepsilon}
\newcommand{\ee}{e}
\newcommand{\dd}{\,\mathrm{d}}
\newcommand{\hf}[4]{\,{}_1F_2\!\left(#1\,;\,#2,#3\,;\,#4\right)}
\newcommand{\sF}{\widetilde F}
\newcommand{\sG}{\widetilde G}
\newcommand{\sY}{\widetilde Y}
\title{\vspace{-2.0em}Comment on ``Analytical fits to the\\ synchrotron functions''}
\author{Aviv Orly\\[3pt]{\small\Affiliation}\\{\small\Correspondence}}
\date{}
\definecolor{codebody}{HTML}{F5F8FB}
\definecolor{codehead}{HTML}{E3EFF2}
\definecolor{kwviolet}{HTML}{61399B}
\definecolor{funcblue}{HTML}{145893}
\definecolor{commentgreen}{HTML}{23614F}
\newcommand{\command}[1]{\detokenize{#1}}
\newcommand{\kw}[1]{\textcolor{kwviolet}{\bfseries#1}}
\newcommand{\fn}[1]{\textcolor{teal}{\detokenize{#1}}}
\newcommand{\callname}[1]{\textcolor{funcblue}{\detokenize{#1}}}
\newcommand{\literal}[1]{\textcolor{rust}{#1}}
\newcommand{\result}[1]{\hfill{\color{commentgreen}\# \detokenize{#1}}}
\newsavebox{\codebox}
\newenvironment{examplebox}[2]{%
  \par\addvspace{9pt}\noindent
  \setlength{\fboxsep}{0pt}%
  \begin{lrbox}{\codebox}\begin{minipage}{\dimexpr\linewidth-2.4pt\relax}
  \colorbox{codehead}{\makebox[\linewidth][l]{\hspace*{9pt}%
    \rule[-4.8pt]{0pt}{16.8pt}\sffamily\bfseries\color{navy}#1%
    \hfill{\footnotesize\color{teal}#2}\hspace*{9pt}}}\par
  \vspace{5pt}\noindent\hspace*{9pt}%
  \begin{minipage}{\dimexpr\linewidth-18pt\relax}
  \ttfamily\normalsize\color{ink}\raggedright\ignorespaces
}{%
  \end{minipage}\par\vspace{7pt}\end{minipage}\end{lrbox}%
  {\color{teal}\vrule width 2.4pt}\colorbox{codebody}{\usebox{\codebox}}%
  \par\addvspace{6pt}\noindent\ignorespacesafterend
}
\begin{document}
\maketitle
\vspace{-2.2em}
\begin{abstract}
\noindent
Accurate and computationally efficient evaluation of the synchrotron
functions $F(x)$ and $G(x)$ is essential for modeling synchrotron radiation
in astrophysical applications. We revisit the useful analytical approximations
introduced by Fouka and Ouichaoui (2013), which have found applications
in a variety of astrophysical studies. We demonstrate that the absolute
relative error for $F(x)$ diverges to infinity as $x\to\infty$, whereas
that for $G(x)$ exceeds the reported upper limit by more than 12 orders
of magnitude at large $x$.

Exploiting the asymptotic behavior of both functions, we develop efficient,
smooth, pole-free rational approximations valid over the entire positive
real axis. In high-precision tests, the largest absolute relative errors were below
$3.31\times10^{-13}$ for degree $(7,7)$ with separate scales and
$3.37\times10^{-17}$ for degree $(14,14)$ with a common scale.

Our open-source Python package AccurPy, available on PyPI,
uses a separate piecewise algorithm to evaluate $F(x)$
with near-machine precision in tens of nanoseconds per value on the test
machine. On a common grid of 843 inputs, its maximum absolute relative
error was more than three orders of magnitude smaller than that of the
GNU Scientific Library (GSL).
\end{abstract}

\section{Introduction}
The synchrotron functions describe spectral power and polarization at
dimensionless frequency $x>0$ \cite{westfold,fo}. In terms of the modified
Bessel function $K_\nu$ of the second kind,
\begin{equation}\label{eq:def}
 F(x)=x\int_x^\infty K_{5/3}(v)\dd v,\qquad
 G(x)=xK_{2/3}(x).
\end{equation}
The fits of Fouka and Ouichaoui (FO) \cite{fo} have been used in models
of radio galaxies \cite{ohmura} and supernovae \cite{wu}. With
$A=2^{2/3}\Gamma(2/3)$ and $B=\sqrt{\pi/2}$, the endpoint expansions are \cite{dlmf}
\begin{align}
 F(x)&=Ax^{1/3}-\frac{\pi}{\sqrt{3}}x+O(x^{7/3}),&
 G(x)&=\tfrac12 A x^{1/3}+O(x^{5/3}) \quad(x\to0^+).\label{eq:small}
\end{align}
As $x\to\infty$,
\begin{align}
 F(x)&=B\sqrt{x}\,\ee^{-x}
   \left(1+\frac{55}{72x}+O(x^{-2})\right),\label{eq:farf}\\
 G(x)&=B\sqrt{x}\,\ee^{-x}
   \left(1+\frac{7}{72x}+O(x^{-2})\right).\label{eq:farg}
\end{align}
Thus $F/G$ tends to 2 at zero and 1 at infinity. FO report errors below
$0.26\%$ for $F$ and $0.035\%$ for $G$ without specifying a validation
interval in their tables. We test these thresholds for $x>0$ using
the signed relative error
\begin{equation}\label{eq:err}
 \er_Y(x)=1-\frac{\widehat Y(x)}{Y(x)},
\end{equation}
where $\widehat Y$ approximates $Y$. We report fractions unless marked as percentages.

\section{Reference values}\label{sec:reference}
We work with $\sY(x)=\ee^x\,Y(x)$, where $Y$ denotes either function in
\eqref{eq:def}. In particular, $\sG(x)=x\ee^x\,K_{2/3}(x)$ can be
evaluated directly in arbitrary precision. To verify $\sF$ we use two
independent representations.

\subsection{Exact representation and expansion at zero}
Set $z=x^2/4$. In the Mellin--Barnes representation with kernel $z^{-s}$,
$K_{5/3}(x)$ has the gamma factors
$\tfrac12\Gamma(s-5/6)\Gamma(s+5/6)$.
A vertical contour with $\Re s>5/6$ allows the integration in
\eqref{eq:def}. Integration of $v^{-2s}$ introduces
$1/(2s-1)=\Gamma(s-1/2)/[2\Gamma(s+1/2)]$. In the convention of
\cite[Sec.~16.17]{dlmf} this gives
\begin{equation}\label{eq:meijer}
 F(x)=\frac{x^2}{4}\,
 G^{3,0}_{1,3}\!\left(z\,\middle|\,
   \begin{matrix}1/2\\-5/6,\,-1/2,\,5/6\end{matrix}\right).
\end{equation}
Expanding the three families of poles yields the equivalent expression
\begin{equation}\label{eq:hyp}
\begin{aligned}
 F(x)={}&A x^{1/3}\hf{-\tfrac13}{\tfrac23}{-\tfrac23}{z}
                  -\frac{\pi}{\sqrt3}x\\[3pt]
 &-\frac{27\Gamma(1/3)}{160}x^2z^{5/6}
       \hf{\tfrac43}{\tfrac83}{\tfrac73}{z}.
\end{aligned}
\end{equation}
Multiplication by $\ee^x$ gives
\begin{equation}\label{eq:smallscaled}
 \sF(x)=Ax^{1/3}-\frac{\pi}{\sqrt3}x+Ax^{4/3}+O(x^2).
\end{equation}
The $x^{4/3}$ term arises from the linear term of the exponential.
The two hypergeometric contributions in \eqref{eq:hyp} nearly cancel
at large $x$, so working precision and the choice of switch point matter.

\subsection{Expansion at infinity and independent quadrature}
Write the standard Bessel expansion \cite[Eq.~10.40.2]{dlmf} and the
corresponding expansion of $\sF$ as
\[
 \ee^x\,K_{5/3}(x)\sim Bx^{-1/2}\sum_{k\ge0}a_kx^{-k},\qquad
 \sF(x)\sim B\sqrt{x}\sum_{k\ge0}M_kx^{-k}.
\]
From $-(F/x)'=K_{5/3}$ and the recurrence for the Bessel coefficients,
$a_0=M_0=1$ and, for $k\ge1$,
\begin{equation}\label{eq:rec}
 a_k=\frac{100/9-(2k-1)^2}{8k}a_{k-1},\qquad
 M_k=a_k-\left(k-\tfrac12\right)M_{k-1}.
\end{equation}
In particular, $M_1=55/72$ and $M_2=-10151/10368$.

For validation we used \texttt{mpmath} 1.3.0 with 120 decimal working
digits. We evaluated \eqref{eq:hyp} below $x=90$ and summed terms
$k=0,\ldots,99$ of \eqref{eq:rec} at and above 90. The independent
check uses the integral representation of $K_\nu$
\cite[Eq.~10.32.9]{dlmf}. Interchanging two positive integrals gives
\begin{equation}\label{eq:integrals}
 \begin{pmatrix}\sF(x)\\ \sG(x)\end{pmatrix}
 = x\int_0^\infty \ee^{-2x\sinh^2(v/2)}\,
  \begin{pmatrix}
  \cosh(5v/3)/\cosh v\\ \cosh(2v/3)
  \end{pmatrix}\dd v .
\end{equation}
For the values tested we used 90 decimal working digits and divided
the integration interval at $x(\cosh v-1)=0,1,8,40,120,400$,
omitting the remaining tail. The relative differences for $\sF$ at
$x=89.99,90,200$ were approximately $4.2\times10^{-43}$,
$1.1\times10^{-39}$ and $3.4\times10^{-74}$, respectively.
At the inputs in Table~\ref{tab:points}, the two methods agreed to
better than $10^{-30}$ in relative terms. These are pointwise checks.

\section{Testing the published fits}\label{sec:fo}
\subsection{A common expression for the error}
For each target $Y$, let $C_F=A$, $C_G=A/2$ and
\[
 H_j(x)=\sum_{k=1}^{n_j}a^{(j)}_k x^{1/k}\quad(j=1,2).
\]
We use the signed entries of FO Table~4 for $F$ ($n_1=n_2=3$)
and FO Table~3 for $G$ ($n_1=n_2=4$). The latter table approximates
$K_{2/3}$, so both terms must be multiplied by $x$ to obtain $G$
\cite[Sec.~3.2]{fo}. For either target the resulting formula is
\begin{equation}\label{eq:fit}
 Y_{\FO}(x)=C_Y x^{1/3}\,\ee^{H_1(x)}
           +B\sqrt{x}\,\ee^{-x}\,\left(1-\ee^{H_2(x)}\right).
\end{equation}
Set $D_Y(x)=\sY(x)/(B\sqrt{x})$ and $L_Y(x)=x+H_1(x)$. Then
\begin{equation}\label{eq:exact}
 \boxed{\displaystyle
 \er_Y(x)=1-\frac{1-\ee^{H_2(x)}
                +(C_Y/B)x^{-1/6}\,\ee^{L_Y(x)}}{D_Y(x)}.}
\end{equation}
This identity avoids division of two exponentially small quantities.
Near zero, $1-\ee^{H_2}$ can be computed with $-\operatorname{expm1}(H_2)$.
The terms in the numerator and the factor $D_Y$ all contribute
to the error at finite $x$.

\begin{table}[!htbp]
\centering
\caption{Pointwise checks of FO Tables 3 and 4. The two middle columns
are unscaled. The last two columns give absolute relative errors in percent.}
\label{tab:points}
\small
\begin{tabular}{@{}ccrrrc@{}}
\toprule
$Y$ & $x$ & $Y(x)$ & $Y_{\FO}(x)$ & Measured & FO threshold\\
\midrule
$F$ & $10$ & $1.9223826430\times10^{-4}$ & $1.9324709261\times10^{-4}$ & $0.524780\%$ & $0.26\%$\\
$G$ & $10^{-8}$ & $2.3155091053\times10^{-3}$ & $2.3173438500\times10^{-3}$ & $0.079237\%$ & $0.035\%$\\
\bottomrule
\end{tabular}
\end{table}

\subsection{The unbounded relative error for \texorpdfstring{$F$}{F}}
For $F$, the published first exponent gives
\begin{equation}\label{eq:LF}
 L_F(x)=0.02052161115521312\,x
 -0.83333239129525072\sqrt{x}+0.15541796026816246\,x^{1/3}.
\end{equation}
The second exponent is
\[
 H_2(x)=-0.0469247165562628882\,x
        -0.70055018056462881\sqrt{x}+0.0103876297841949544\,x^{1/3}.
\]
Thus $H_2\to-\infty$, $D_F\to1$, and the positive linear term in
$L_F$ dominates. It follows that
\[
 \er_F(x)\sim-\frac{A}{B}x^{-1/6}\,\ee^{L_F(x)}
 \longrightarrow-\infty.
\]
The fit itself tends to zero. Its first contribution decays more slowly
than $F$. Given $H_2\to-\infty$, convergence of the ratio to unity is
equivalent to $L_F-(\log x)/6\to-\infty$. A coefficient
$a_1^{(1)}<-1$ suffices. If $a_1^{(1)}=-1$, the remaining terms decide
the limit. The error exceeds the stated threshold at $x=10$, inside the range
plotted in FO Figure~6. Its magnitude exceeds even the $0.4\%$ vertical
scale of that figure. This observation concerns the printed coefficients
and does not establish how the original plot was produced.

\subsection{A finite peak for \texorpdfstring{$G$}{G}}
\begin{figure}[!htbp]
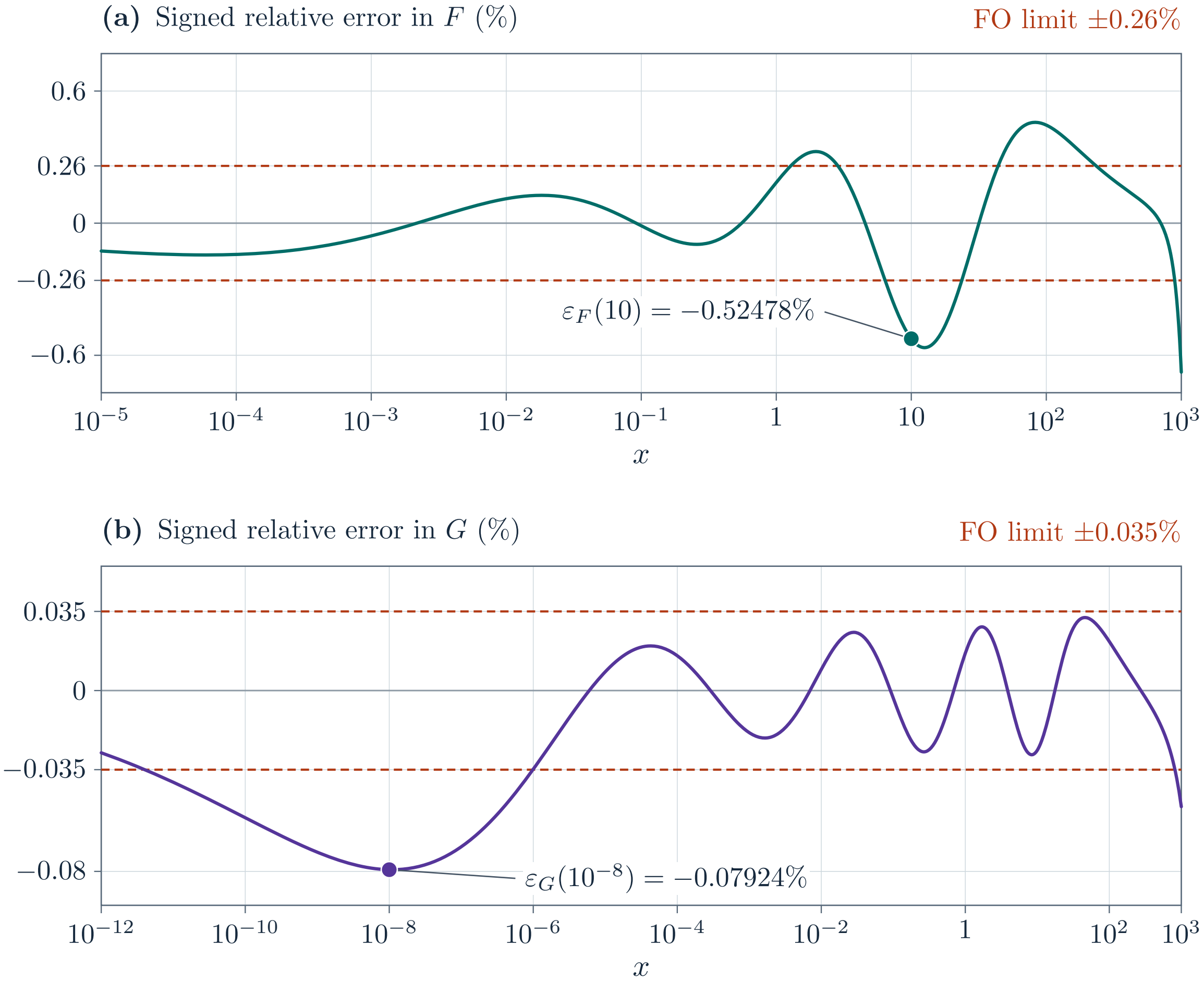

\centering

\caption{Signed relative errors of the fits published by Fouka and Ouichaoui
(FO). Both horizontal axes are logarithmic. The dashed lines mark the
reported thresholds with both signs. The points correspond to
Table~\ref{tab:points}.}
\label{fig:fo}
\end{figure}

\begin{figure}[!htbp]
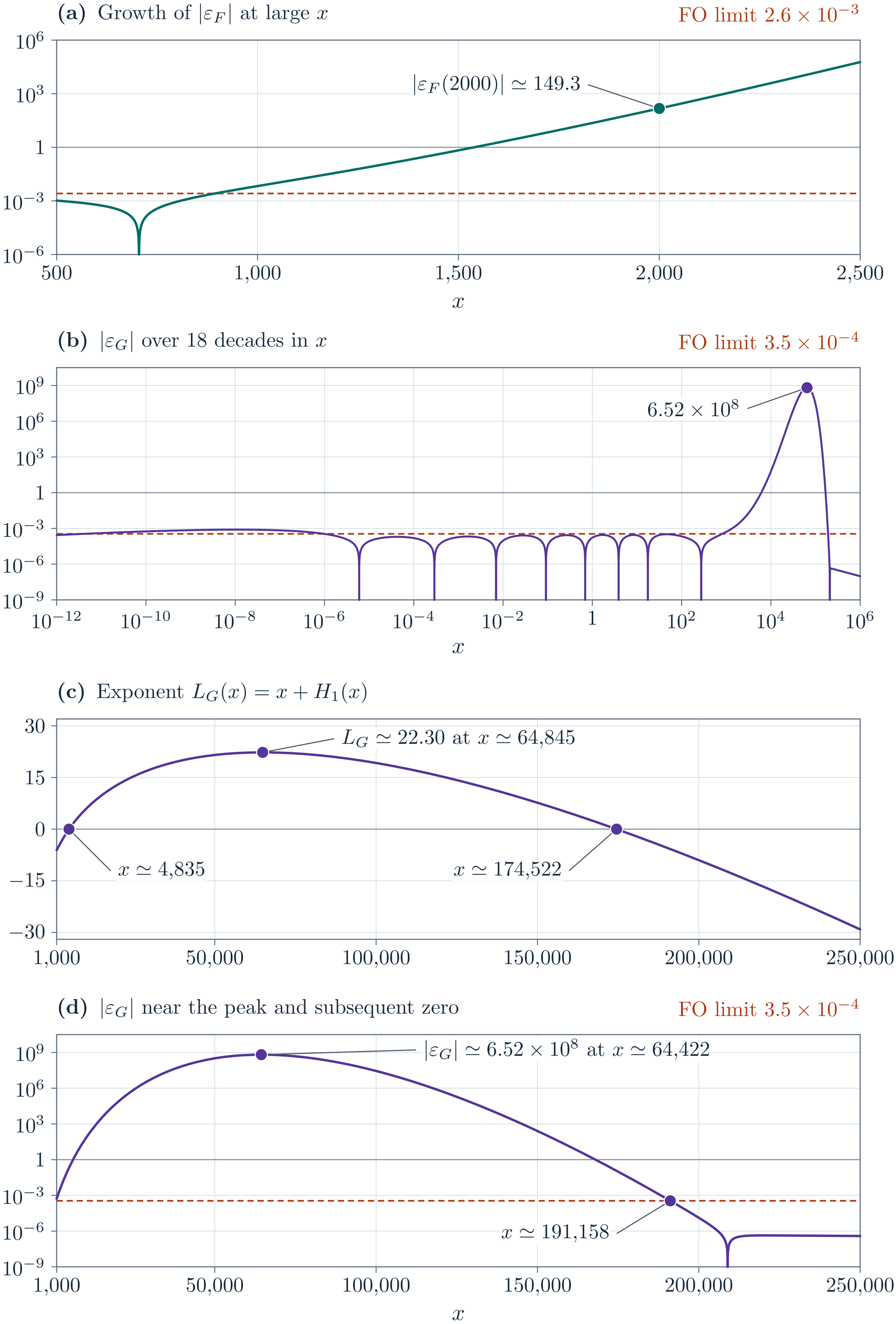

\centering
%
\caption{Absolute relative errors as fractions, with the FO thresholds dashed.
(a) The error in $F$ grows rapidly beyond $x\simeq894$.
(b) The error in $G$ peaks and then falls below the threshold.
(c,d) On a common linear $x$ axis, the exponent and the error peak at
slightly different locations. Dips that reach the lower edge of a
logarithmic plot indicate zeros, including the one near $x=208{,}933$.}
\label{fig:tails}
\end{figure}

For the higher-accuracy fit in FO Table~3,
\begin{equation}\label{eq:LG}
\begin{aligned}
 L_G(x)={}&-0.0010216415582440\,x+0.88350305221249859\sqrt{x}\\
          &-3.6240174463901829\,x^{1/3}+0.57393980442916881\,x^{1/4}.
\end{aligned}
\end{equation}
The second exponent is
\[
\begin{aligned}
 H_2(x)={}&-0.2493940736333195\,x+0.9122693061687756\sqrt{x}\\
          &+1.2051408667145216\,x^{1/3}-5.5227048291651126\,x^{1/4}.
\end{aligned}
\]
Both $L_G$ and $H_2$ tend to $-\infty$. In consequence,
$\er_G(x)\sim 7/(72x)$ as $x\to\infty$.
At large but finite $x$, $L_G$ is positive between its two largest
zeros, near $4835.44$ and $174521.88$, and reaches a local maximum
near $64845$. At $x=10^{4.8}$, $L_G\simeq22.2863$ and
\eqref{eq:exact} gives $|\er_G|\simeq6.48744\times10^8$ as a fraction
(Figure~\ref{fig:tails}b).
This effect persists in scaled arithmetic. The value of $G$
there is only about $2.34\times10^{-27400}$, so its practical significance
depends on whether a calculation uses a scaled function, a ratio or the
unscaled flux. The counterexample at $x=10^{-8}$
in Figure~\ref{fig:fo}b is well within the range of binary64 arithmetic.
Near $x=64{,}422$, $|\er_G|$ reaches about $6.52\times10^8$, or
$1.86\times10^{12}$ times the reported threshold of $3.5\times10^{-4}$.
This peak precedes the maximum of $L_G$ (Figure~\ref{fig:tails}c,d).
We located it by finding a zero of the centered difference of $\er_G$
with step $10^{-12}x$.

\FloatBarrier

\clearpage
\clearpage

\FloatBarrier

\begingroup
\setlength{\abovedisplayskip}{8pt}
\setlength{\belowdisplayskip}{8pt}
\setlength{\belowdisplayshortskip}{4pt}
\section{Rational approximations on a compact interval}\label{sec:fits}
\subsection{Envelope and variable}
A common envelope can reproduce the powers in \eqref{eq:small}--\eqref{eq:farg}
because $1/3+1/6=1/2$. We take
\begin{equation}\label{eq:envelope}
 E(x)=\ee^{-x}\,x^{1/3}(1+x)^{1/6},\qquad
 t=\left(\frac{x}{1+x}\right)^{1/3},\qquad
 x=\frac{t^3}{1-t^3}.
\end{equation}
The map sends $(0,\infty)$ bijectively onto $(0,1)$. The reduced target extends continuously,
\begin{equation}\label{eq:reduced}
 h_Y(t)=\frac{Y(x)}{E(x)}=\frac{\sqrt{1-t^3}}{t}\sY(x),
 \qquad h_Y(0)=C_Y,\quad h_Y(1)=B.
\end{equation}
For a type-$(n,n)$ rational approximant $R_{Y,n}$ to $h_Y$ we obtain
\begin{equation}\label{eq:ansatz}
 \widehat Y_n(x)=E(x)R_{Y,n}(t),\qquad
 \er_{Y,n}=1-R_{Y,n}(t)/h_Y(t).
\end{equation}
The endpoint powers are exact. The tests include errors in both leading constants.

\subsection{Relative Remez exchange}
For all four fits we minimize $\max_{0\le t\le1}|1-R/h_Y|$ over pole-free
rational functions. Set $u=2t-1$ and write $R=P(u)/Q(u)$ with $Q(0)=1$.
Seeking $2n+2$ alternating extrema in the nondegenerate case \cite{remez},
we solve at the support points $u_i$
\begin{equation}\label{eq:exchange}
 P(u_i)=h_Y((1+u_i)/2)Q(u_i)\big[1+(-1)^i\eta\big],
 \qquad 0\le i\le 2n+1.
\end{equation}
Newton iteration starts at $\eta=0$, $Q=1$ and stops when $|\Delta\eta|<10^{-32}|\eta|$.

The initial points are $v_i=-\cos(i\pi/(2n+1))$, with one exception.
For $G$ at $n=7$ the first iterate from these points had a pole
in the interval. We therefore used
$u_i=v_i+(0.05+0.2v_i)(1-v_i^2)$ for that initialization.
We exchanged the support with the alternating extrema on the 513
points $-\cos(j\pi/512)$ until the selected indices stopped changing.
We then refined every interior extremum by a Newton step using centered
differences of the signed error in $u$ with spacing $10^{-14}$.
After each update we solved \eqref{eq:exchange} again, stopping when
the maximum proposed displacement fell below $10^{-20}$.

We fitted at 130 decimal working digits using \eqref{eq:hyp} up to
$x=100$ and 114 terms of the tail (including $M_0$) above 100.
Validation used the settings of Section~\ref{sec:reference}.

\subsection{Coefficients for evaluation}\label{sec:bern}
With $b_{k,n}(t)=\binom nk t^k(1-t)^{n-k}$, the coefficients in
Appendix~\ref{app:coeff} define
\begin{equation}\label{eq:bernstein}
 \boxed{\displaystyle R_{Y,n}(t)=
 \frac{\sum_{k=0}^n p_k b_{k,n}(t)}{\sum_{k=0}^n q_k b_{k,n}(t)}.}
\end{equation}
All tabulated coefficients are positive, so neither sum suffers cancellation.
The denominator is a convex combination bounded below by $\min_k q_k>0$.
This excludes poles on $[0,1]$. The approximations are real analytic for $x>0$.

For these four fits we rounded the power coefficients to 30 significant
digits, then substituted $u=2t-1$ using exact rational arithmetic.
For coefficients $c_j$ of $t^j$, the Bernstein coefficients are
$\sum_{j=0}^k c_j\binom{k}{j}/\binom{n}{j}$.
We normalized both vectors to $q_0=1$ and rounded to 24 significant digits.

\clearpage
\endgroup
\section{Numerical results}
\subsection{Accuracy of the printed coefficients}
We tested all four sets of rounded coefficients on two grids
constructed separately from the 513-point exchange grid. The first grid comprised
$x_k=10^{k/50}$ for $k=-700,\ldots,600$. The second used
$t_j=[1-\cos(j\pi/1100)]/2$ for $j=0,\ldots,1100$,
including the two analytic limits in \eqref{eq:reduced}.
Table~\ref{tab:errors} gives the largest errors observed.
Figure~\ref{fig:fits} shows the signed errors against
$s=\arccos(1-2t)/\pi$. This coordinate spreads out the extrema near
both endpoints. Neither the sampled maxima nor the finite-precision
alternation test certifies a supremum over the continuum.

\begin{table}[!htbp]
\centering
\caption{Largest observed absolute relative errors, as fractions.
The last column is the smallest printed Bernstein coefficient of the
denominator, rounded down for use as a lower bound.}
\label{tab:errors}

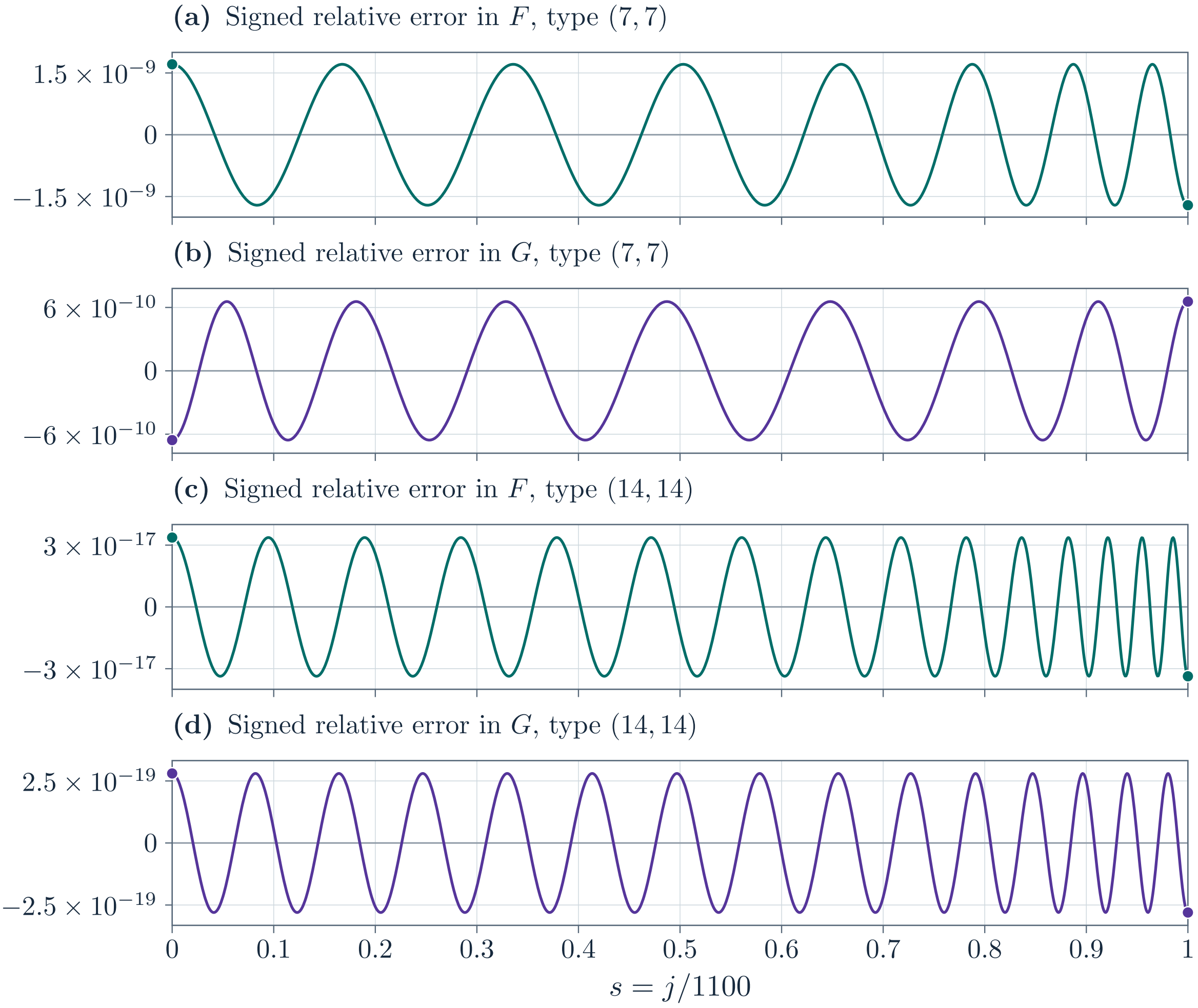
\caption{High-precision evaluation of the signed errors for $c=1$. The horizontal coordinate
$s=j/1100$ corresponds to $t=(1-\cos\pi s)/2$. Dots show the limiting
errors at $x=0$ and $x\to\infty$. Each panel has its own vertical scale.}
\label{fig:fits}
\end{figure}

\FloatBarrier

\clearpage
\subsection{Changing the scale at fixed degree}\label{sec:altd}
The choice of scale in \eqref{eq:envelope} affects accuracy. To see how
much can be gained at degree seven, introduce a positive parameter $c$,
\begin{equation}\label{eq:scale}
 t_c=\left(\frac{x}{x+c}\right)^{1/3},\qquad
 E_c(x)=\sqrt c\,\ee^{-x}\,x^{1/3}(x+c)^{1/6},\qquad
 \widehat Y_{7,c}(x)=E_c(x)R_{Y,7,c}(t_c).
\end{equation}
This recovers \eqref{eq:envelope} for $c=1$. The factor $\sqrt c$ fixes
the normalization used in the coefficient tables. The endpoint values
of $Y/E_c$ are $C_Y c^{-2/3}$ and $B c^{-1/2}$. Each scale therefore requires its own set of coefficients.

In an earlier scan over $c$, we fitted the reduced target
\[
  \frac{Y(x)}{E_c(x)} = \frac{t_c^2\sY(x)}{x\sqrt{1-t_c^3}}.
\]
We selected one fit for each function. Their power coefficients use
$u_c=(2t_c-1)/(1-2\times10^{-16})$. We absorbed this affine map into the Bernstein coefficients
by the conversion in Section~\ref{sec:bern} and evaluated the printed
values with $c$ taken as an exact decimal. For the second test grid we
used the same 1,101 nodes in $t_c$, with $x=ct_c^3/(1-t_c^3)$ and the
limits above. The comparison illustrates the effect of the map.
We do not claim that either scale is optimal.
Figure~\ref{fig:scale} uses the same horizontal coordinate as
Figure~\ref{fig:fits}, now applied to $t_c$.

\begin{table}[!htbp]
\centering
\caption{Largest observed absolute relative errors for type $(7,7)$
with a separate scale for each target. The coefficients in
Tables~\ref{tab:Falt} and~\ref{tab:Galt} take $t_c$ directly.}
\label{tab:scales}

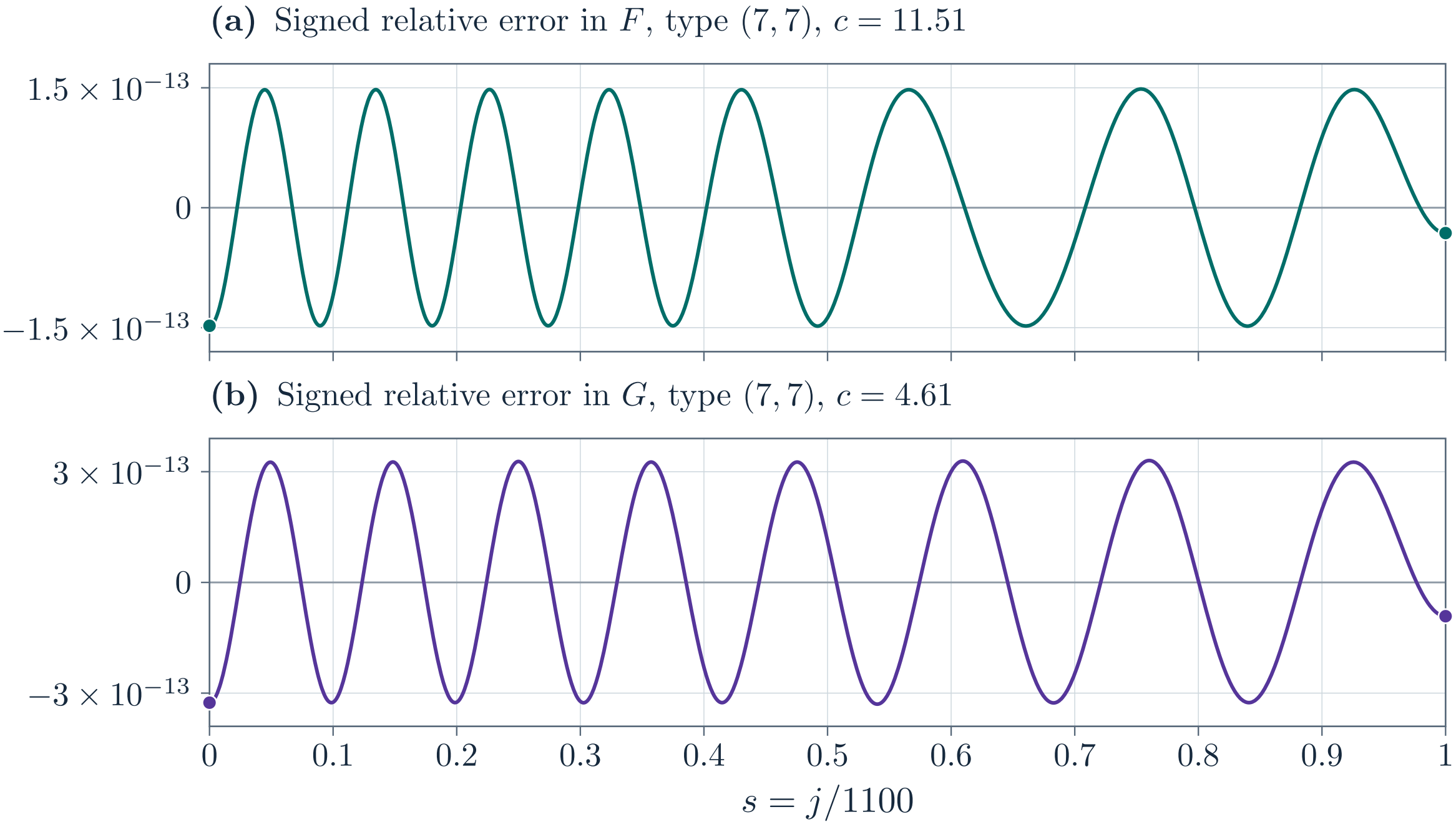
\caption{High-precision evaluation of the signed errors for the separate scales in
Table~\ref{tab:scales}. The same $s$ gives the same $t_c=(1-\cos\pi s)/2$
but different $x=ct_c^3/(1-t_c^3)$ in the two panels. Dots indicate the
endpoint limits.}
\label{fig:scale}
\end{figure}
\FloatBarrier

\clearpage
\subsection{Comparison with earlier analytical expressions}
For comparison, we consider the simpler approximations derived in our
earlier work \cite[Appendix A.5, Eqs.~(A10)--(A11)]{orly}.
With $w=2x/\pi$, they read
\begin{equation}\label{eq:old}
\begin{aligned}
 F_{\mathrm{O}}(x)&=\ee^{-x}\,
 \frac{(230/107)\,x^{1/3}+x-0.7078\,x^{0.701}}{U_F(x)^{0.42219}},\\[6pt]
 G_{\mathrm{O}}(x)&=\ee^{-x}\,\frac{(115/107)\,x^{1/3}+x}{U_G(x)^{19/108}},
\end{aligned}
\end{equation}
where
\begin{equation*}
\begin{aligned}
 U_F(x)={}&1+2.835x^{0.61264}-0.967x^{0.3792}-0.701x^{0.8239}\\
          &\hspace{1em}-0.61264x^{0.89696}+w^{1/0.84438},\\[3pt]
 U_G(x)={}&1+3.96x^{0.6366}+4.815x^{1.425}+1.74x^{2.1711}+w^{54/19}.
\end{aligned}
\end{equation*}
On the 1,301-point $x$ grid, the largest absolute relative errors were $9.0680\times10^{-5}$ for $F_{\mathrm O}$
and $6.3001\times10^{-5}$ for $G_{\mathrm O}$. Both recover the leading
power at zero. Their leading constants exceed the exact values by
about $2.079\times10^{-6}$ in relative terms. At infinity they recover
the leading term $B\sqrt{x}\,\ee^{-x}$.
Figure~\ref{fig:earlier} shows where the largest discrepancies occur.

\begin{figure}[!htbp]
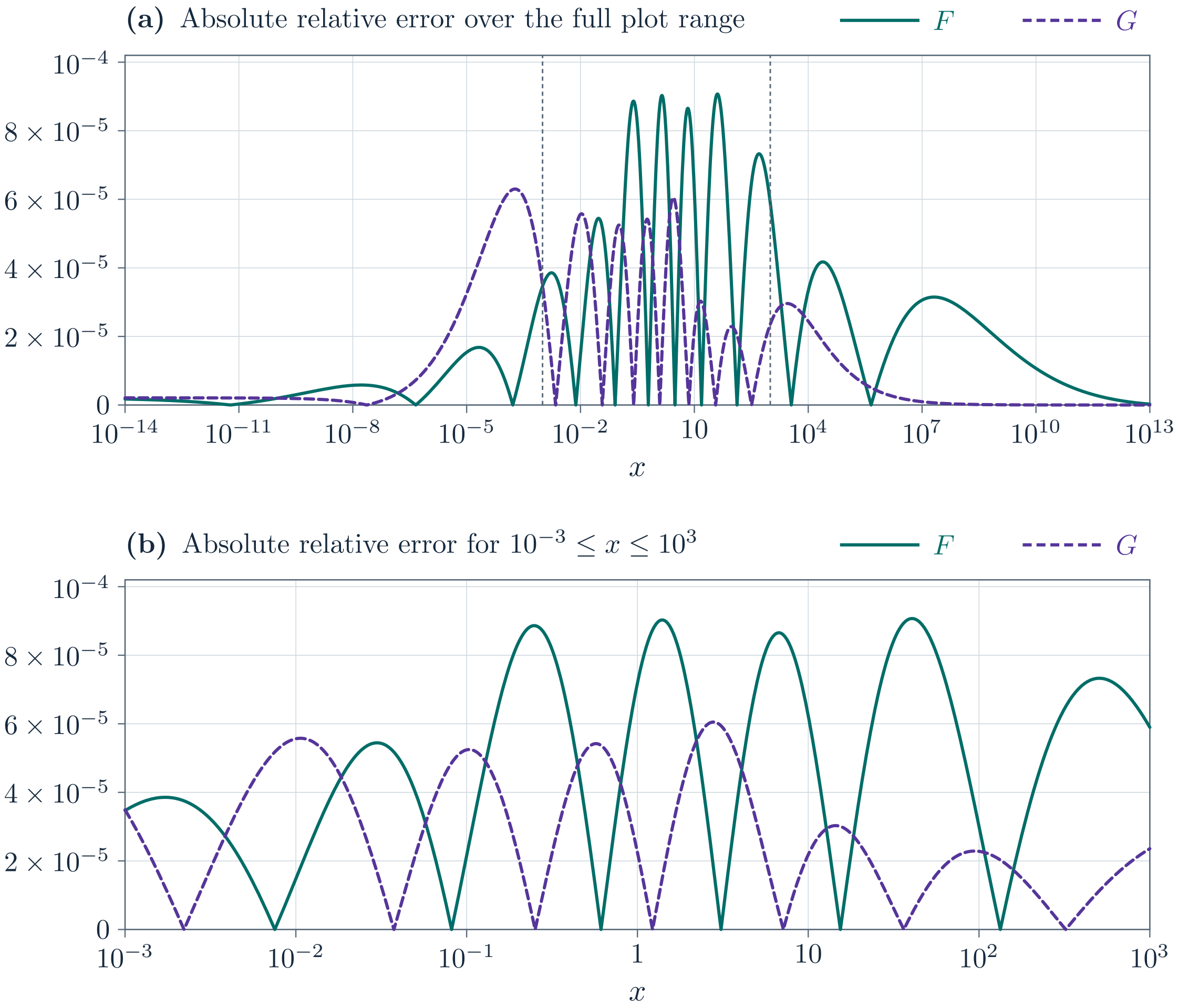

\centering

\caption{Absolute relative errors of the earlier expressions in
\eqref{eq:old}, evaluated with the same reference functions as
the rational fits. Panel (b) expands the interval between the vertical
dotted lines in panel (a). Both panels use the same vertical scale.}
\label{fig:earlier}
\end{figure}
\FloatBarrier

\clearpage
\subsection{Evaluation in binary64}
The errors in Tables~\ref{tab:errors} and~\ref{tab:scales} describe the
mathematical approximations. In the power representation of $R_{G,14}$,
rounding just the coefficients to binary64 before
high-precision evaluation at $x=100$ changes the ratio by roughly
$1.07\times10^{-13}$ in relative terms. This illustrates why the
coefficient basis matters. Near $t_c=1$ the identity
\[
 1-t_c=\frac{c}{x+c}\,\frac{1}{1+t_c+t_c^2}
\]
avoids subtracting nearly equal numbers when forming the Bernstein
weights. For large $x$ we evaluate $\ee^x\,\widehat Y$ directly by omitting
$\ee^{-x}$ from the envelope. For example, at $x=1000$ the unscaled
value $G(x)\simeq2.01\times10^{-433}$ is below the smallest positive
binary64 number.

We rounded the 1,301 inputs to binary64 and ran the Python evaluator
without \texttt{mpmath}. A separate process computed the reference at
each exact binary64 input. The evaluator uses the identity above for
$t_c>1/2$, \texttt{math.fsum} for the Bernstein sums and
$\sqrt c\,\sqrt[3]{x}\sqrt{\sqrt[3]{x+c}}$ for the scaled envelope.
At degree 14, rounding dominates the errors in Table~\ref{tab:float}.

\begin{table}[!htbp]
\centering
\caption{Largest observed absolute relative errors of the scaled
binary64 implementation. For the separate scales, $c=11.51$ for $F$
and $c=4.61$ for $G$.}
\label{tab:float}
\begin{tabular}{@{}lcc@{}}
\toprule
Approximation & $\sF$ & $\sG$\\
\midrule
$(7,7)$, common scale & $1.711\times10^{-9}$ & $6.559\times10^{-10}$\\
$(7,7)$, separate scales & $1.484\times10^{-13}$ & $3.299\times10^{-13}$\\
$(14,14)$, common scale & $6.656\times10^{-16}$ & $7.665\times10^{-16}$\\
\bottomrule
\end{tabular}
\end{table}
\FloatBarrier
At $c=1$ and equal degrees, the two functions share $t$, $E$ and the
basis weights. The ratio $R_{G,n}/R_{F,n}$ approximates $G/F$ even when
both functions underflow. For $|\er_{F,n}|<1$,
\[
 \left|1-\frac{R_{G,n}/R_{F,n}}{G/F}\right|
 \le \frac{|\er_{F,n}|+|\er_{G,n}|}{1-|\er_{F,n}|}.
\]

\subsection{Comparison with the GNU Scientific Library}\label{sec:pair}
Piecewise Chebyshev expansions have long been used for synchrotron
functions \cite{macleod}. We compared the GNU Scientific Library (GSL)
2.8 \cite{gsl} and AccurPy 0.2.3 \cite{accurpy} on the same \emph{unscaled}
$F(x)$ using \texttt{\detokenize{gsl_sf_synchrotron_1}} and \texttt{\detokenize{fm_scaled}},
respectively. We retained the 843 binary64 inputs $x_k\le700$
($-700\le k\le142$) to avoid underflow. We saved both outputs and
computed errors separately using Section~\ref{sec:reference}.

\begin{table}[!htbp]
\centering
\caption{Absolute relative errors for $F$ on the 843-point grid and median
time per scalar call, with the middle 50\% in brackets.}
\label{tab:paired}
\small
\begin{tabular}{@{}lrrrc@{}}
\toprule
Library & Median error & Mean error & Maximum error & Time (ns)\\
\midrule
AccurPy & $8.65\times10^{-17}$ & $1.01\times10^{-16}$ & $5.01\times10^{-16}$ & $44.3$ [$43.3$--$50.2$]\\
GSL & $5.25\times10^{-16}$ & $3.41\times10^{-15}$ & $7.10\times10^{-13}$ & $67.7$ [$67.1$--$69.6$]\\
\bottomrule
\end{tabular}
\end{table}
\FloatBarrier

AccurPy had the smaller error at 771 points and GSL at 28, with 44 ties.
The maxima occurred at different inputs, $x\simeq7.94\times10^{-9}$ for
AccurPy and $x\simeq3.981$ for GSL. The ratio of the maxima (GSL to AccurPy)
was about 1,418 on this grid.

In a separate check at $x=4$, GSL gave absolute relative errors of
$8.64\times10^{-13}$ for $F$ and $9.70\times10^{-13}$ for $G$.
At the next binary64 number above 4, they were $2.45\times10^{-16}$
and $2.95\times10^{-16}$. These values alone do not establish a
discontinuity in a derivative.

\clearpage
\subsection{Accuracy and timing of the AccurPy C extension}\label{sec:timing}
In AccurPy 0.2.3, \texttt{syncF} and \texttt{fm} return $\sF(x)=\ee^x\,F(x)$,
while \texttt{\detokenize{fm_scaled}} returns $F(x)$ (\mbox{Appendix~\ref{app:python}}).
The C extension uses 63 type-$(5,5)$ segments for $10^{-7}\le x\le10^6$
and expansions elsewhere. It is separate from the global fits of
Section~\ref{sec:fits} and the earlier internal type-$(14,14)$ fit.

All calls in Tables~\ref{tab:paired} and~\ref{tab:time} ran without
\texttt{mpmath}. Scalar and array outputs of \texttt{syncF} agreed bit for bit
on both grids. A separate process computed references at the exact
binary64 inputs.

On 10,000 approximately log-spaced inputs from $10^{-100}$ to $10^{100}$,
the largest observed absolute relative error in $\sF$ was $4.14\times10^{-16}$.
On the 1,301-point grid of Table~\ref{tab:float}, one error exceeded
the $4.5\times10^{-16}$ level quoted in the package documentation
(Figure~\ref{fig:native}). At this input, absent from the wider grid,
rounding the reference to binary64 before comparison would reduce
the measured error from $4.97\times10^{-16}$ to $4.04\times10^{-16}$.

\begin{figure}[!htbp]
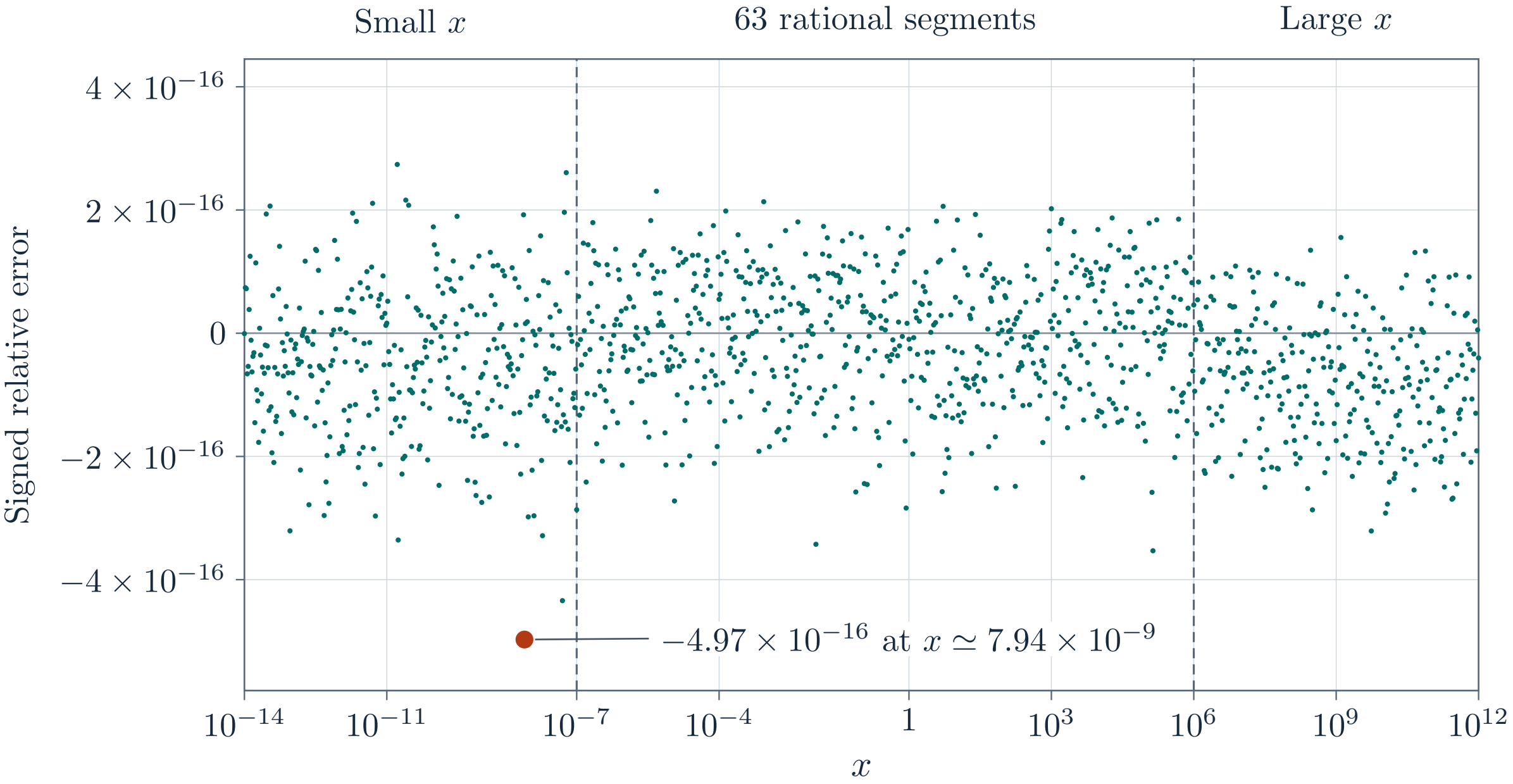

\centering

\caption{Signed relative error $1-\texttt{syncF}(x)/\sF(x)$ of AccurPy 0.2.3 on
the 1,301-point grid. Each point represents one measured result.
The dashed lines indicate the two changes of algorithm. The highlighted
point has the largest absolute relative error on this grid.}
\label{fig:native}
\end{figure}
\FloatBarrier

We used one logical CPU of an Intel Xeon Platinum 8573C under x86-64
Linux with GCC 14.2.0, CPython 3.12.16 and NumPy 2.3.5.
After one warm-up batch per case, we timed calls with \texttt{timeit},
including loop and allocation costs but excluding input preparation
and reference evaluation. Table~\ref{tab:paired} used matched
CPython \texttt{\detokenize{METH_O}} calls with a C wrapper for GSL. We alternated
the order in 24 batch pairs, each batch covering the grid 1,000 times
in ascending order. Table~\ref{tab:time} used 21 batches per case.

\begin{table}[!htbp]
\centering
\caption{Time per value for \texttt{syncF} ($\sF$). Each array contained the 1,301 inputs in ascending order.}
\label{tab:time}
\begin{tabular}{@{}lrrr@{}}
\toprule
Input & Calls per batch & Median (ns) & Middle 50\% (ns)\\
\midrule
Scalar, $x=10^{-8}$ & $10^6$ & 54.9 & 50.8--65.3\\
Scalar, $x=1$ & $10^6$ & 41.1 & 38.1--44.8\\
Scalar, $x=10^{10}$ & $10^6$ & 42.4 & 39.6--46.1\\
Array, 1,301 values & $10^3$ & 17.9 & 16.4--20.7\\
\bottomrule
\end{tabular}
\end{table}
\FloatBarrier

\clearpage
\section{Conclusion}
The fits computed from the published FO coefficients exceed the stated error thresholds at
$x=10$ for $F$ and $x=10^{-8}$ for $G$. Scaling by the common
exponential identifies two different causes. The relative error
of the $F$ fit grows without bound, whereas that of the $G$ fit
passes through a large peak before tending to zero. The reported errors therefore cannot serve as uniform bounds on $x>0$.

The four fits with $c=1$ share a variable and an envelope. At degree
seven, using a separate scale for each function reduces the largest
observed errors by more than three orders of magnitude. All six fits
are smooth and pole-free for $x>0$. In the separate test of unscaled
$F$ in Table~\ref{tab:paired}, AccurPy had both a smaller maximum error
and a shorter median call time than GSL on the tested grid.

\paragraph{Correspondence with the original authors.}
On 30 July 2025, the author emailed the first version of this comment
to Mourad Fouka and Saad Ouichaoui, the authors of Ref.~\cite{fo},
and invited them to comment on the analysis. As of 17 December 2026,
the author had received no reply from either researcher.

\paragraph{Reproducibility.}
The ancillary files include all six coefficient sets, the Remez solver
for $c=1$, reference and binary64 routines, figure data, exact binary64
inputs and outputs, and timing records. The scripts use Python 3.11 or
later and \texttt{mpmath} 1.3.0. Repeating the library benchmarks also
requires AccurPy, NumPy, GSL and a C compiler.

\paragraph{Use of generative AI.}
OpenAI's ChatGPT assisted with revising the manuscript, checking the
derivations, writing and running the fitting and validation code, and
preparing the figures.

\clearpage
\appendix
\section{Bernstein coefficients}\label{app:coeff}
For $c=1$, use $t$ and $E$ from \eqref{eq:envelope}. For the two other
scales, use $t_c$ and $E_c$ from \eqref{eq:scale}. Evaluate
\eqref{eq:bernstein} in the indicated variable and multiply by the
corresponding envelope. The binomial factor is part of the basis.
All six tables use $q_0=1$.

\subsection*{Synchrotron function $F$}
\begin{table}[!htbp]
\centering
\caption{Bernstein coefficients for $F$, type $(7,7)$, $c=1$.}
\label{tab:F7}
\small
\renewcommand{\arraystretch}{1.04}
\begin{tabular}{@{}r@{\hspace{1.5em}}r@{\hspace{1.8em}}r@{}}
\toprule
$k$ & $p_k$ & $q_k$\\
\midrule
0 & \texttt{2.14952823785742646076006} & \texttt{1.00000000000000000000000}\\
1 & \texttt{1.71432661546713435647393} & \texttt{0.797536145437307056521906}\\
2 & \texttt{1.24413267621180827788225} & \texttt{0.618975917503974005146843}\\
3 & \texttt{0.768839367916479106402360} & \texttt{0.420235030185178949738226}\\
4 & \texttt{0.361484937178451450619567} & \texttt{0.223282032740035799096723}\\
5 & \texttt{0.125787170554045884609850} & \texttt{0.0873138556530664841299901}\\
6 & \texttt{0.0329610023008798500135141} & \texttt{0.0249391661192414066655744}\\
7 & \texttt{0.00665903357224504277348353} & \texttt{0.00531314006807344316143379}\\
\bottomrule
\end{tabular}
\end{table}

\begin{table}[!htbp]
\centering
\caption{Bernstein coefficients for $F$, type $(14,14)$, $c=1$.}
\label{tab:F14}
\small
\renewcommand{\arraystretch}{1.04}
\begin{tabular}{@{}r@{\hspace{1.5em}}r@{\hspace{1.8em}}r@{}}
\toprule
$k$ & $p_k$ & $q_k$\\
\midrule
0 & \texttt{2.14952824153447856432758} & \texttt{1.00000000000000000000000}\\
1 & \texttt{1.46524147441456642170086} & \texttt{0.681657233481414228987550}\\
2 & \texttt{0.955512777197478711143316} & \texttt{0.453794753423044297862538}\\
3 & \texttt{0.585756668402330523071186} & \texttt{0.287701778177429092904337}\\
4 & \texttt{0.330851678733065910327098} & \texttt{0.169721412473479464641680}\\
5 & \texttt{0.168136619754351457935958} & \texttt{0.0907925041537010612402134}\\
6 & \texttt{0.0749247966539062895810634} & \texttt{0.0428658454616070710082276}\\
7 & \texttt{0.0286394620173442788271494} & \texttt{0.0174270086534921903804318}\\
8 & \texttt{0.00925702873770858332614507} & \texttt{0.00598853118380877720766639}\\
9 & \texttt{0.00251413652271720692103791} & \texttt{0.00172063539461182660275659}\\
10 & \texttt{0.000573523677390228184256475} & \texttt{0.000411873491516615738653295}\\
11 & \texttt{0.000110258559443784975658224} & \texttt{0.0000823048560764560143595362}\\
12 & \texttt{0.0000179621617485578107007110} & \texttt{0.0000138101453294445749666965}\\
13 & \texttt{0.00000249646178616427840924606} & \texttt{0.00000196143428420695375981218}\\
14 & \texttt{0.000000298246636428064044578687} & \texttt{0.000000237966386517337735743060}\\
\bottomrule
\end{tabular}
\end{table}

\begin{table}[!htbp]
\centering
\caption{Bernstein coefficients for $F$, type $(7,7)$, $c=11.51$.}
\label{tab:Falt}
\small
\renewcommand{\arraystretch}{1.04}
\begin{tabular}{@{}r@{\hspace{1.5em}}r@{\hspace{1.8em}}r@{}}
\toprule
$k$ & $p_k$ & $q_k$\\
\midrule
0 & \texttt{0.421657283361062003631789} & \texttt{1.00000000000000000000000}\\
1 & \texttt{0.649250480710799578544720} & \texttt{1.53975872429973407039874}\\
2 & \texttt{1.01403160726937029019887} & \texttt{2.60970946909103711833712}\\
3 & \texttt{1.67011426855358521049454} & \texttt{4.71561680013250543580287}\\
4 & \texttt{3.00136834267193575875827} & \texttt{9.05200300271596403722152}\\
5 & \texttt{5.94431594923975762639015} & \texttt{18.3399276826562260564206}\\
6 & \texttt{13.0973032597874975298904} & \texttt{39.1692648903889319687220}\\
7 & \texttt{31.9333799020412553545294} & \texttt{86.4415629963965117370113}\\
\bottomrule
\end{tabular}
\end{table}

\clearpage
\subsection*{Complementary function $G$}
Tables~\ref{tab:G7} and~\ref{tab:G14} use the common scale $c=1$.
Table~\ref{tab:Galt} uses $c=4.61$ in both the argument and the envelope
of \eqref{eq:scale}. In all three cases the coefficients are in order of
increasing $k$.
\begin{table}[!htbp]
\centering
\caption{Bernstein coefficients for $G$, type $(7,7)$, $c=1$.}
\label{tab:G7}
\small
\renewcommand{\arraystretch}{1.04}
\begin{tabular}{@{}r@{\hspace{1.5em}}r@{\hspace{1.8em}}r@{}}
\toprule
$k$ & $p_k$ & $q_k$\\
\midrule
0 & \texttt{1.07476412147214905525261} & \texttt{1.00000000000000000000000}\\
1 & \texttt{6.69307336609189070851651} & \texttt{6.22748127287703559747436}\\
2 & \texttt{10.2663350099603781400857} & \texttt{9.55217307678611767850414}\\
3 & \texttt{12.3042267116084157520341} & \texttt{11.4245324007844997114217}\\
4 & \texttt{11.9018180931791968729541} & \texttt{10.1404632146547403648041}\\
5 & \texttt{6.75294288434750534606910} & \texttt{5.50396980655029313915309}\\
6 & \texttt{2.10329987018667695863831} & \texttt{1.68304860414243588125813}\\
7 & \texttt{0.204582384208866132077521} & \texttt{0.163233125879554557693150}\\
\bottomrule
\end{tabular}
\end{table}

\begin{table}[!htbp]
\centering
\caption{Bernstein coefficients for $G$, type $(14,14)$, $c=1$.}
\label{tab:G14}
\small
\renewcommand{\arraystretch}{1.04}
\begin{tabular}{@{}r@{\hspace{1.5em}}r@{\hspace{1.8em}}r@{}}
\toprule
$k$ & $p_k$ & $q_k$\\
\midrule
0 & \texttt{1.07476412076723931805397} & \texttt{1.00000000000000000000000}\\
1 & \texttt{0.920889468802922185035468} & \texttt{0.856829374007692939014814}\\
2 & \texttt{0.781818275785503257270582} & \texttt{0.727432429757135205382993}\\
3 & \texttt{0.650112381403536816183984} & \texttt{0.602599052498759986333232}\\
4 & \texttt{0.522439101376741772009885} & \texttt{0.479784163507725531311214}\\
5 & \texttt{0.399053621128822857259537} & \texttt{0.360925313030578632256671}\\
6 & \texttt{0.283768101272414428319854} & \texttt{0.251464358375565508837033}\\
7 & \texttt{0.183199666559319190871244} & \texttt{0.158598709293744082636116}\\
8 & \texttt{0.104511388225218418063386} & \texttt{0.0884653938905003710656507}\\
9 & \texttt{0.0515651108239596156283947} & \texttt{0.0428337558583481108651734}\\
10 & \texttt{0.0217420020162902226914160} & \texttt{0.0178030014953091706881791}\\
11 & \texttt{0.00780651689750329940832078} & \texttt{0.00632640191554099049653102}\\
12 & \texttt{0.00239197985208111542596977} & \texttt{0.00192450219737952999153148}\\
13 & \texttt{0.000628848901072236077100185} & \texttt{0.000503444953077997736806686}\\
14 & \texttt{0.000142852145893440098204641} & \texttt{0.000113979521685934298561370}\\
\bottomrule
\end{tabular}
\end{table}

\begin{table}[!htbp]
\centering
\caption{Bernstein coefficients for $G$, type $(7,7)$, $c=4.61$.}
\label{tab:Galt}
\small
\renewcommand{\arraystretch}{1.04}
\begin{tabular}{@{}r@{\hspace{1.5em}}r@{\hspace{1.8em}}r@{}}
\toprule
$k$ & $p_k$ & $q_k$\\
\midrule
0 & \texttt{0.388012642402600746224123} & \texttt{1.00000000000000000000000}\\
1 & \texttt{0.627854403889602165184283} & \texttt{1.61812872904550590162304}\\
2 & \texttt{1.08448485178196206166472} & \texttt{2.79497297932236646045881}\\
3 & \texttt{2.02332448007545910141031} & \texttt{5.08763157249819005709548}\\
4 & \texttt{4.07212821465602526621473} & \texttt{9.69587373717732459408899}\\
5 & \texttt{8.76458964067971056699108} & \texttt{19.2423440053329453873312}\\
6 & \texttt{20.0440557349013700112493} & \texttt{39.4602111708260270720363}\\
7 & \texttt{47.9228528563242999816005} & \texttt{82.0981154297461845477517}\\
\bottomrule
\end{tabular}
\end{table}

\clearpage
\section{Using AccurPy in Python}\label{app:python}
AccurPy is available from the
\href{https://pypi.org/project/accurpy/}{Python Package Index (PyPI)}.
The examples use version 0.2.3 and require no ancillary files or \texttt{mpmath}. Run the first command in a terminal
and the Python examples in order in the same session.

\begin{examplebox}{Install AccurPy}{Terminal}
\callname{python} -m pip \kw{install} \fn{accurpy}
\end{examplebox}
To select the exact release used here, replace \texttt{accurpy} with
\texttt{accurpy==0.2.3}. The installer also fetches NumPy. If a compatible
wheel is unavailable, building the extension requires a C compiler
and the Python development headers.

\subsection*{Choosing the return value}
For $x>0$, the suffix \texttt{\detokenize{_scaled}}
denotes multiplication by $\ee^{-x}$, which converts the result of
\texttt{syncF} to $F(x)$. Version 0.2.3 has no public routine for $G$.

\begin{center}
\renewcommand{\arraystretch}{1.15}
\begin{tabular*}{.94\linewidth}{@{\extracolsep{\fill}}lll@{}}
\toprule
Python call & Result & Typical use\\
\midrule
\texttt{\detokenize{fm_scaled(x)}} & $F(x)$ & Direct evaluation of \eqref{eq:def}\\
\texttt{syncF(x)} & $\sF(x)=\ee^x\,F(x)$ & Large $x$ or logarithmic spectra\\
\bottomrule
\end{tabular*}
\end{center}

\begin{examplebox}{Evaluate a single input}{Python}
\kw{from} \command{accurpy} \kw{import} \callname{fm_scaled}, \callname{syncF}\\[3pt]
x = \literal{1.0}\\
\fn{print}(\callname{fm_scaled}(x))\result{0.651422815355364}\\
\fn{print}(\callname{syncF}(x))\result{1.7707508016241178}
\end{examplebox}
\begin{examplebox}{Evaluate a frequency grid}{Python \enspace/\enspace NumPy}
\kw{import} \command{numpy} \kw{as} \command{np}\\[3pt]
x = np.\callname{array}([\literal{0.1}, \literal{1.0}, \literal{10.0}])\\
values = \callname{fm_scaled}(x)\\
\fn{print}\command{(values)}\result{[8.18185535e-01 6.51422815e-01 1.92238264e-04]}
\end{examplebox}
Both functions accept NumPy arrays and return an array of the same shape.
The displayed array values are rounded by NumPy.

\subsection*{Avoiding underflow}
At $x=1000$, $F(x)$ is positive but too small to represent in binary64.
Compute its natural logarithm from $\log F(x)=\log\sF(x)-x$.

\begin{examplebox}{Compute log F without underflow}{Python}
x = \literal{1000.0}\\
\fn{print}(\callname{fm_scaled}(x))\result{0.0}\\
\fn{print}(\callname{syncF}(x))\result{39.66350968202402}\\
\fn{print}(np.\callname{log}(\callname{syncF}(x)) - x)\result{-996.319568386572}
\end{examplebox}

\end{document}